\pdfoutput=1
\documentclass[10pt,letterpaper,twocolumn]{article}
\makeatletter\newif\iflatexml
\@ifundefined{lx@tag}{}{\latexmltrue}\@ifundefined{lx@note}{}{\latexmltrue}\@ifundefined{@ADDCLASS}{}{\latexmltrue}\makeatother
\usepackage[T1]{fontenc}
\usepackage[utf8]{inputenc}
\usepackage{lmodern}
\usepackage[margin=1in,columnsep=.22in]{geometry}
\usepackage[svgnames]{xcolor}
\usepackage{amsmath,amssymb,amsthm,booktabs,microtype,tikz}
\usepackage{flafter}
\iflatexml\newcommand{\needspace}[1]{}\else\usepackage{needspace}\fi
\usepackage[unicode,hidelinks]{hyperref}
\iflatexml\else\usepackage{embedfile}\fi
\hypersetup{pdftitle={ælla: A double date for Alice and Bob – Deterministic protocol size is not multiplicative},pdfauthor={Achille Brighton}}
\newtheoremstyle{tight}{5pt plus 1pt minus 1pt}{5pt plus 1pt minus 1pt}{\itshape}{}{\bfseries}{.}{.5em}{}
\theoremstyle{tight}
\newtheorem{theorem}{Theorem}
\makeatletter
\iflatexml\else
\renewcommand\paragraph{\@startsection{paragraph}{4}{\z@}{1.45ex \@plus .5ex \@minus .3ex}{-1em}{\normalfont\normalsize\bfseries}}
\g@addto@macro\normalsize{\abovedisplayskip=4pt plus 2pt minus 2pt \belowdisplayskip=4pt plus 2pt minus 2pt \abovedisplayshortskip=1pt plus 2pt \belowdisplayshortskip=4pt plus 2pt minus 2pt}
\g@addto@macro\small{\abovedisplayskip=4pt plus 2pt minus 2pt \belowdisplayskip=4pt plus 2pt minus 2pt \abovedisplayshortskip=1pt plus 2pt \belowdisplayshortskip=3pt plus 2pt minus 2pt}
\fi
\makeatother
\iflatexml
\newcommand{\hiddencol}[1]{}\newcommand{\hiddenrow}[2]{}
\else
\newcommand{\hiddencol}[1]{\node[inner sep=0pt,font=\normalsize,text=d#1] at (#1,1.11) {#1};}
\newcommand{\hiddenrow}[2]{\node[inner sep=0pt,font=\tiny] at (3.5,-#1-.1) {\pdfliteral direct{3 Tr}#2\pdfliteral direct{0 Tr}};}
\fi
\newcommand{\size}{\mathsf{L}}
\newcommand{\dep}{\mathsf{D}}
\newcommand{\arxiv}[1]{\href{https://arxiv.org/abs/#1}{\texttt{arXiv:#1}}}
\newcommand{\row}[1]{\mathsf R_{#1}}
\newcommand{\col}[1]{\mathsf C_{#1}}
\newcommand{\ourword}{\textup{ælla}}
\colorlet{d0}{Black}\colorlet{d1}{Red}\colorlet{d2}{Orange}\colorlet{d3}{Gold}
\colorlet{d4}{LightPink}\colorlet{d5}{LightBlue}\colorlet{d6}{DarkBlue}\colorlet{d7}{Gray}
\iflatexml
\title{\ourword: A double date for Alice and Bob\\ {\small Deterministic protocol size is not multiplicative}}
\else
\title{\vspace{-.41in}\ourword: A double date for Alice and Bob\\[3pt]\large Deterministic protocol size is not multiplicative\vspace{-4pt}}
\fi
\author{Achille Brighton}
\date{}
\begin{document}
\iflatexml\else
\IfFileExists{anc/check.py}{\embedfile[filespec=check.py,mimetype=text/plain,desc={Python checker: the computer checks of the paper, a replay of the two-copy protocol, and three more counterexamples}]{anc/check.py}}{}
\IfFileExists{anc/handproof.pdf}{\embedfile[filespec=handproof.pdf,mimetype=application/pdf,desc={A proof without a computer that L(F) = 14}]{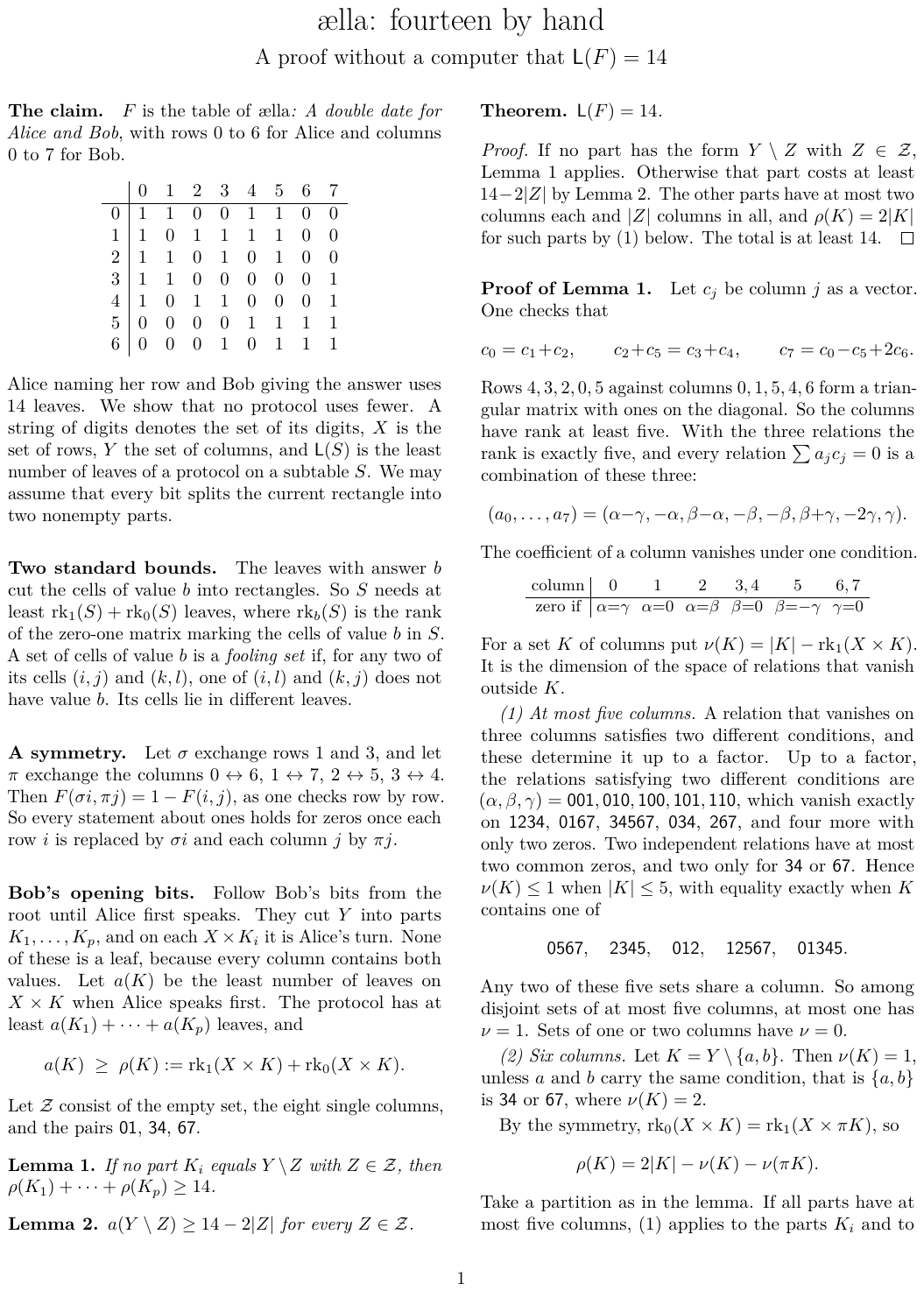}}{}
\fi
\makeatletter
\twocolumn[\begin{@twocolumnfalse}
\maketitle
\vspace{-2.6em}
\begin{center}\begin{minipage}{5.36in}\small\noindent
We give counterexamples to multiplicativity of deterministic protocol size, among them a table $F$ on three bits per player with $\size(F)=14$ and $\size(F^{\times2})\leq192<196$. We name such tables \ourword{} and show that no Boolean one uses fewer bits. Two copies are cheaper solved together than apart: love is strictly submultiplicative.
\end{minipage}\end{center}
\vspace{.45em}\vspace{15pt}
\end{@twocolumnfalse}]
\makeatother
{\setlength{\parindent}{0pt}\setlength{\parskip}{3pt}
Alice and Bob are going on a date. They each have a copy of a table of anonymous intimate desires published by a researcher. Alice knows her secret response number. Bob knows his secret desire.

\begin{figure}[t]\centering
\begin{tikzpicture}[x=5.2mm,y=4.5mm]
 \node[font=\scriptsize] at (3.5,2.05) {desire};
 \node[font=\scriptsize,rotate=90] at (-2.05,-3.1) {response};
 \foreach \c in {0,...,7} {\fill[d\c] (\c-.34,.72) rectangle (\c+.34,1.5); \hiddencol{\c}}
 \draw[line width=.4pt] (-1.6,.4) -- (7.6,.4);
 \draw[line width=.4pt] (-.62,1.6) -- (-.62,-6.55);
 \foreach \row [count=\r from 0] in {{1,1,0,0,1,1,0,0},{1,0,1,1,1,1,0,0},{1,1,0,1,0,1,0,0},{1,1,0,0,0,0,0,1},{1,0,1,1,0,0,0,1},{0,0,0,0,1,1,1,1},{0,0,0,1,0,1,1,1}}
  {\node[font=\scriptsize] at (-1.1,-\r-.1) {\r};
   \foreach \v [count=\c from 0] in \row
    {\ifnum\v=1 \draw[line width=.5pt,line cap=round,line join=round] (\c-.2,-\r-.13) -- (\c-.07,-\r-.33) -- (\c+.24,-\r+.15);\fi}}
 \foreach \s [count=\r from 0] in {11001100,10111100,11010100,11000001,10110001,00001111,00010111}
  {\hiddenrow{\r}{\s}}
\end{tikzpicture}\\[3pt]
{\small a $7\times8$ \ourword{} table}
\end{figure}

{\centering\itshape What's the minimum number of bits\\ they must exchange to know if they're a match?\par}

Four in the worst case. Bob sends three bits and Alice sends one back.

\looseness=-1 Now make it a double date. Alice knows both women's response numbers. Bob knows both men's secret desires.

{\centering\itshape Can Alice and Bob figure out who's getting lucky\\ with fewer possible conversations\\ than treating each couple separately?\par}

Surprisingly, yes.
\[
\boxed{\size(F^{\times2})\leq192<196=\size(F)^2.}
\]
\par}

\paragraph{Setup.}
\looseness=-1 Alice receives $x\in X$, Bob receives $y\in Y$, and both must learn $f(x,y)$. Each internal node of a deterministic protocol tree asks one player for a bit. Each leaf specifies an output, and its inputs form a monochromatic rectangle. A leaf is a possible conversation. Write $\size(f)$ for the minimum number of leaves, also called the \emph{protocol partition number}~\cite{Kamiyama,KN,Wu}, and $\dep(f)$ for the minimum depth, the number of bits in the worst case. The two minima may be attained by different trees. In $f^{\times2}$ Alice receives $(x_1,x_2)$, Bob receives $(y_1,y_2)$, and both must learn $(f(x_1,y_1),f(x_2,y_2))$. Running separate protocols gives $\size(f^{\times2})\leq\size(f)^2$. We identify $f$ with its table of values, and call the table \emph{Boolean} if its entries are $0$ and $1$.

\needspace{7\baselineskip}
\paragraph{Definition.}
If two copies of a table can squeeze into fewer leaves than the square, $\size(f^{\times2})<\size(f)^2$, the table is \textbf{\ourword}. The number of leaves saved, $\size(f)^2-\size(f^{\times2})$, is the table's \textbf{kink}. A double date with a kink of zero means the couples have nothing to tell each other, and a positive kink means that one couple's conversation lets you skip part of the other's.

\needspace{9\baselineskip}
\begin{theorem}[\ourword{} tables exist]\label{thm:exists}
\looseness=-1 The table above is \ourword. More precisely, let $F(x,y)=1$ if its row $x$ has a check mark in column $y$, and $F(x,y)=0$ otherwise. Then
\[
\begin{gathered}
\size(F)=14,\qquad \dep(F)=4,\\
168\leq\size(F^{\times2})\leq192<14^2,\qquad \dep(F^{\times2})=8.
\end{gathered}
\]
\end{theorem}

\needspace{4\baselineskip}
\begin{theorem}[it takes three bits]\label{thm:size}
\looseness=-1 No Boolean table with at most four rows, or at most four columns, is \ourword. For such a table $f$, in fact $\size(f^{\times k})=\size(f)^k$ for every $k\geq1$.
\end{theorem}
\noindent
\looseness=-1 Rows and columns are numbered from zero, the columns from left to right. Duplicating a row of $F$ gives a Boolean \ourword{} table on three bits per player, with the same costs. By Theorem~\ref{thm:size}, no Boolean \ourword{} table uses fewer bits.

\paragraph{Proof of Theorem~\ref{thm:exists}: one copy.}
A first bit splits the rows or the columns of a rectangle into two nonempty parts, and the protocol continues independently on each. So the minimum number of leaves $d(S)$ on a rectangle $S$ is $1$ if $S$ is monochromatic, and otherwise the least value of $d(S_0)+d(S_1)$ over all such splits. Evaluating this recursion by computer on all $(2^8-1)(2^7-1)=32{,}385$ rectangles gives $d(I\times Y)=2|I|$ for every nonempty set $I$ of rows. In particular $\size(F)=14$. Alice naming her row and Bob giving the answer attains the bound. The ancillary note \texttt{handproof.pdf} proves the bound by hand. It also cuts $F$ into twelve monochromatic rectangles, so counting rectangles cannot give fourteen.

\pagebreak
\paragraph{Two copies: the kiss-and-tell protocol.}
A string of digits denotes the set of its digits. Bob groups his first column according to $A$ and his second according to $B$. He announces the index $i$ in the right-hand array.
\[
\begin{array}{c|ccc}
 i&0&1&2\\\hline
 A_i&2&345&0167\\
 B_i&016&23&457
\end{array}
\qquad
\begin{array}{c|ccc}
 &B_0&B_1&B_2\\\hline
 A_0&0&0&2\\
 A_1&0&1&1\\
 A_2&2&1&2
\end{array}
\]
\looseness=-1 Indices are cyclic. In class $i$ the first column lies in $U_i=A_i\cup A_{i+1}$ and the second in $V_i=B_i\cup B_{i+1}$, with the corner $A_{i+1}\times B_{i+1}$ excluded. Solve copy two on $V_i$ first. If its leaf misses $B_i$, then the first column must lie in $A_i$. This is where the leaves are saved: the second couple's conversation tells on the first.

Write $\row{S}(P,Q)$ for Alice choosing $P$ on rows in $S$ and $Q$ otherwise. Define $\col{S}$ analogously for Bob. The following six-leaf trees use all seven rows. Their column domains are indicated at left.
{\small
\[
\begin{array}{@{}r@{\ \ }l@{}}
2345 & P=\row{01345}\bigl(\col{23}(\row{14}(1,0),\row{34}(0,1)),\col{24}(0,1)\bigr)\\
0126 & Q=\row{023}\bigl(\col{01}(1,0),\row{14}(\col{02}(1,0),\col{012}(0,1))\bigr)\\
0567 & K=\row{012}\bigl(\col{05}(1,0),\row{34}(\col{56}(0,1),\col{0}(0,1))\bigr)
\end{array}
\]}%
In brackets Bob chooses a branch by its column domain. A digit in brackets denotes a single column, on which Alice sends the answer using two leaves.
\par\vspace{4pt}{\centering\small\setlength{\tabcolsep}{4pt}
\begin{tabular}{@{}ccllc@{}}
\toprule
 & copy two & \multicolumn{2}{c}{copy one, if that leaf} &\\
 $i$ & on $V_i$ & meets $B_i$ & misses $B_i$ & leaves\\
\midrule
 0 & $[3,Q]$ & $P$ & $[2]$ & $6\cdot6+2\cdot2=40$\\
 1 & $[P,7]$ & $[1,3,4,K]$ & $[3,4,5]$ & $4\cdot12+4\cdot6=72$\\
 2 & $[1,4,K]$ & $[Q,7]$ & $[Q,7]$ & $10\cdot8=80$\\
\bottomrule
\end{tabular}\par}\vspace{4pt}\noindent
\looseness=-1 In class 0 all six leaves of $Q$ meet $016$. In class 1 four leaves of $P$ meet $23$. The sum is $40+72+80=192$.

\looseness=-1 \emph{Example.} Bob holds columns $(4,5)$ and Alice rows $(5,3)$. Column $4$ lies in $A_1$ and column $5$ in $B_2$, so Bob announces class $1$. Copy two runs $[P,7]$ and ends at the leaf with columns $45$ and rows $34$, answering $0$. That leaf misses $B_1=23$, so the first column lies in $A_1=345$. Bob names it and Alice answers $F(5,4)=1$: six leaves where twelve would otherwise be needed.

\paragraph{Lower bound and depth.}
\looseness=-1 The following cells form a \emph{fooling set}~\cite{KN}: no two of them share a monochromatic rectangle.
\[
\begin{array}{c|cccccc}
 0 &(5,0)&(1,1)&(0,3)&(6,4)&(3,5)&(2,7)\\
 1 &(0,1)&(1,2)&(2,3)&(5,4)&(6,6)&(3,7)
\end{array}
\]
\looseness=-1 Fixing the first copy at each of these twelve cells leaves a protocol for the second copy. The surviving leaf sets are disjoint, since every leaf projects to a monochromatic rectangle in each coordinate. Hence $\size(F^{\times 2})\geq12\cdot14=168$. A depth-$d$ tree has at most $2^d$ leaves. The bounds $14>2^3$ and $168>2^7$ force depths at least four and eight. Sending the column in three bits and the answer in one attains four per copy.\hfill$\square$

\paragraph{Proof of Theorem~\ref{thm:size}.}
\looseness=-1 Let $f$ be Boolean with at most four rows. The case of columns is symmetric. Duplicate rows to reach four and discard repeated columns. These operations preserve all costs. Let $M_b$ indicate the cells with value $b$, and let $r$ be the sum of the ranks of $M_0$ and $M_1$ over $\mathbb F_5$. In any protocol, $M_b$ is the sum of the rank-one indicators of the leaves with output $b$. On $k$ copies the indicator of an output tuple is the tensor product of its coordinate indicators, and ranks multiply. Summing over all tuples gives $\size(f^{\times k})\geq r^k$.

\looseness=-1 Now apply the recursion for $d$, again by computer, to the four-row matrix with all sixteen possible columns. Among its $65{,}535$ nonempty column subsets, $65{,}523$ satisfy $\size(f)=r$. The other twelve consist of the four vertex-edge incidence columns of a four-cycle, optionally with either or both constant columns. For these, with indices modulo four, the four ones at $(i,\{i,i+1\})$ and the four zeros at $(i,\{i+1,i+2\})$ form a fooling set of size eight. Its $k$-fold products give $8^k$ pairwise incompatible cells, and sending the row and the answer uses eight leaves per copy.\hfill$\square$

\paragraph{Remarks.}
\looseness=-1 The exact kink of $F$ is open: it is at least $4$ and at most $28$. The ancillary file \texttt{check.py} runs the computer checks and includes three more counterexamples: tables of sizes $7\times7$, $7\times6$ and $6\times6$. The tables and protocols were found, and this paper was drafted, with the help of AI assistants. By Pálvölgyi's Claim~4.4~\cite{Palvolgyi}, fluent communication costs $\log_2\size(f)$ bits. Theorem~\ref{thm:exists} shows that this cost is not additive, since $\log_2192<2\log_214$. We distinguish this interpretation from the equation printed in Conjecture~4.5 of~\cite{Palvolgyi}, which omits the logarithms. Savings in bits for partial functions are classical~\cite{FKNN}; our tables are total. Wu~\cite{Wu} proves direct-sum lower bounds for protocol size, which limit how large a kink can be. Mackenzie and Saffidine~\cite{MS} study direct sums for depth, which here doubles exactly. Stajano and Harris~\cite{SH} treat the other half of the date: how to say ``I love you'' only if the other person will say ``me too''.

\begingroup\footnotesize\fontsize{7.75}{9.3}\selectfont
\renewcommand{\section}[2]{\par\vspace{1.2ex}\noindent{\normalsize\bfseries #2}\par\vspace{.1ex}}

\endgroup
\end{document}